\RequirePackage{fix-cm}   
\documentclass[aps,pra,reprint,superscriptaddress,nofootinbib,amsmath,amssymb,floatfix]{revtex4-2}
\usepackage{microtype}
\usepackage{amsthm,mathtools}       
\usepackage{graphicx}
\usepackage{xcolor}
\usepackage{tikz}
\usetikzlibrary{arrows.meta,calc,positioning}
\usepackage{enumitem}
\setlist{nosep,leftmargin=1.7em,itemsep=1pt,topsep=2pt}
\usepackage[colorlinks=true,linkcolor=blue,citecolor=blue,urlcolor=blue]{hyperref}
\usepackage[capitalise]{cleveref}
\hypersetup{pdftitle={Which Local Measurements Make Unseen Compositions Predictable?},
            pdfauthor={Andrea Gasparini, Diego Iacopetta}}

\renewcommand{\paragraph}[1]{\par\textbf{#1}\hspace{0.5em}}

\newlength{\widefigure}
\definecolor{ports}{HTML}{257DE0}
\definecolor{links}{HTML}{F47230}
\definecolor{ink}{HTML}{191919}
\definecolor{soft}{HTML}{666666}
\definecolor{hair}{HTML}{C8C8C8}

\newtheorem{theorem}{Theorem}
\newtheorem{proposition}[theorem]{Proposition}

\theoremstyle{definition}

\theoremstyle{remark}

\newcommand{\E}{\mathbb{E}}
\newcommand{\Z}{\mathbb{Z}}

\newcommand{\re}{\operatorname{Re}}

\newcommand{\dd}{\mathrm{d}}
\newcommand{\ee}{\mathrm{e}}
\newcommand{\ii}{\mathrm{i}}
\newcommand{\PhiA}{\Phi_{\!A}}
\newcommand{\PhiB}{\Phi_{\!B}}
\newcommand{\Lone}{L_1}
\newcommand{\Ltwo}{L_2}

\newcommand{\conj}[1]{\overline{#1}}

\begin{document}

\title{Which Local Measurements Make Unseen Compositions Predictable?}

\author{Andrea Gasparini}
\affiliation{Query Machines B.V., Delft, The Netherlands}
\author{Diego Iacopetta}
\affiliation{Query Machines B.V., Delft, The Netherlands}

\date{21 December 2026}

\begin{abstract}
Learning systems are often trained on the parts of a system and then asked about the whole. For quantum
systems this can fail: a model can reproduce every measurement taken on two parts of a device and still be
wrong about what the device does when the parts are connected, however much training data it has. The reason
is interference. In the connected device a particle reaches the output along several paths, and the result
depends on the relative phases of the paths. Each part contributes to these phases, and ordinary measurements
on a part alone do not reveal its contribution. We ask which additional measurements, made on each part
separately, make the connected device predictable. We answer the question for networks in which excitations
hop between sites, for parts without closed loops and noise that commutes with phase rotations. For sets of
measurements taken from a fixed menu, populations and correlations of pairs of sites, we prove a criterion
that tells whether a set determines the output of the connected network. It is necessary and sufficient for
almost every configuration of the phases. In the simplest network with two paths, it singles out four
measurements, two on each part: correlations between the two sites at which the paths pass from one part to
the other. We test the result on two superconducting quantum processors, with phases that we program and keep
hidden from the estimator. After a calibration on three connected configurations, measurements on the separate
parts predict the output for other phases with a mean absolute error of $0.035$ and $0.064$ in units of the
ideal contrast, where simulations of the experiments give about $0.06$. Ordinary measurements alone give
$0.64$ and $0.52$. Correlations along every coupling, with twice the settings and the same shots in each test,
give $0.15$, at coupling strengths for which the theory favours the first choice.
\end{abstract}

\maketitle

\section{Introduction}
\label{sec:intro}

Many predictions concern things that were never observed together. A reasoning system applies, in one chain,
rules that it learned one at a time, and a model trained on the components of a system is asked how the
assembled system behaves. The data describe the parts, and the prediction that matters concerns their
\emph{composition}. The ability to learn from parts and to predict their combinations is called compositional
generalisation, and it is an open problem in machine learning \citep{wiedemer2023,schug2024}.

The problem is sharp for quantum systems, and it matters in practice. A quantum processor is calibrated gate
by gate, and a quantum machine-learning model is built from blocks that are characterised separately, because
the combinations of the parts are too many to measure one by one. Quantum mechanics adds a specific obstacle.
A quantum state is described by complex amplitudes, each with a magnitude and a \emph{phase}. A measurement
on a part returns probabilities, which depend on the magnitudes. When parts are connected, amplitudes that
travel along different paths add, and whether they reinforce or cancel depends on their relative phases. This
is interference. A phase that left no trace in any measurement of a part can therefore decide the outcome of
the whole.

The consequence is a failure that the training data cannot reveal. A model can reproduce every measurement
taken on the parts, with as many repetitions (\emph{shots}) as one likes, and still be wrong about the
composition. \citet{sevi2026} recently made this precise for learned scientific models: when a factor is hidden
on the training support, local data do not identify the composition, and in their analysis only measurements
of the composition repair it. On superconducting processors the same fact is a known limit of the calibration
of pairs of qubits: the hopping phase of a gate ``corresponds to a flux and thus requires a ring of qubits''
\citep{neill2021}, and the phase of a coupling is seen only along a closed path \citep{rosen2024}. Cascaded
linear optical devices have the same problem \citep{laing2012,rausell2024}.

In this paper we ask a constructive question: which measurements, made on each part separately, make the
composition predictable? We study it in a setting that can be solved exactly and that runs on present quantum
processors.

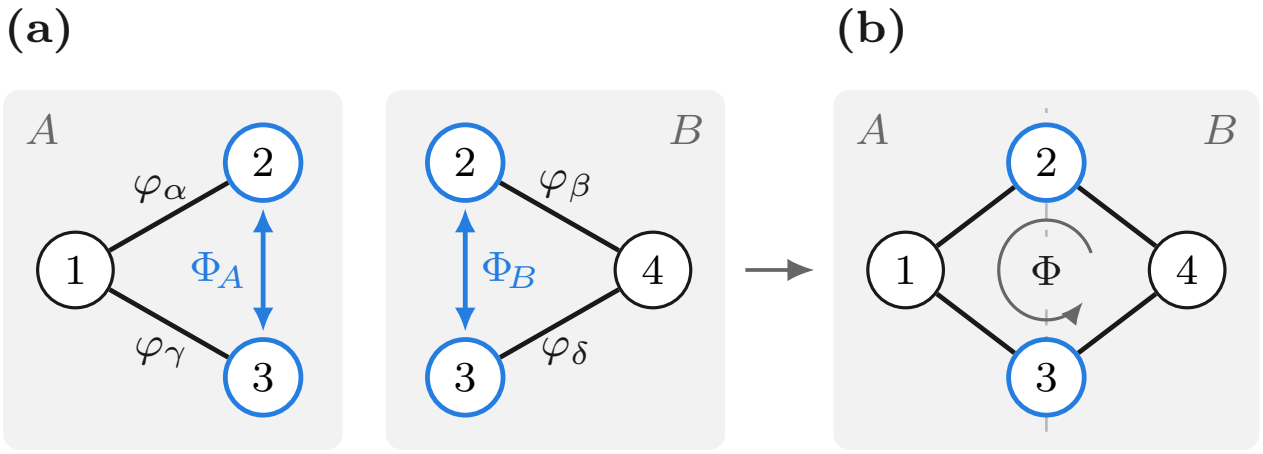
\begin{figure}[t]
\centering
\begin{tikzpicture}[x=0.955cm,y=1.0cm,
  box/.style={rounded corners=3pt,fill=black!5,draw=none},
  site/.style={circle,draw=ink,line width=0.6pt,fill=white,inner sep=0pt,minimum size=5mm,
               font=\fontsize{8}{9.6}\selectfont},
  psite/.style={site,draw=ports,line width=0.9pt},
  link/.style={line width=0.9pt,draw=ink},
  port/.style={line width=0.9pt,draw=ports,{Latex[length=1.6mm,width=1.4mm]}-{Latex[length=1.6mm,width=1.4mm]},
               shorten <=1pt,shorten >=1pt},
  lab/.style={font=\fontsize{8}{9.6}\selectfont,inner sep=1pt,text=ink},
  tag/.style={font=\fontsize{8}{9.6}\selectfont,inner sep=0pt,text=soft},
  head/.style={font=\fontsize{8.5}{10}\selectfont,anchor=base west,inner sep=0pt,text=ink},
  note/.style={font=\fontsize{7.5}{9}\selectfont,text=ink,inner sep=0pt},
  track/.style={line width=2.6pt,draw=black!10,line cap=round}]

\node[head] at (0,3.32) {\textbf{(a)}};
\fill[box] (0,0.62) rectangle (2.35,3.0);
\fill[box] (2.65,0.62) rectangle (5.0,3.0);
\node[tag] at (0.27,2.74) {$A$};
\node[tag] at (4.73,2.74) {$B$};
\node[site]  (a1) at (0.5,1.81) {1};
\node[psite] (a2) at (1.8,2.52) {2};
\node[psite] (a3) at (1.8,1.10) {3};
\draw[link] (a1) -- node[lab,above=2pt,pos=0.44] {$\varphi_\alpha$} (a2);
\draw[link] (a1) -- node[lab,below=2pt,pos=0.44] {$\varphi_\gamma$} (a3);
\draw[port] (a2) -- node[lab,left=1.5pt,text=ports] {$\Phi_{\!A}$} (a3);
\node[psite] (b2) at (3.2,2.52) {2};
\node[psite] (b3) at (3.2,1.10) {3};
\node[site]  (b4) at (4.5,1.81) {4};
\draw[link] (b2) -- node[lab,above=2pt,pos=0.56] {$\varphi_\beta$} (b4);
\draw[link] (b3) -- node[lab,below=2pt,pos=0.56] {$\varphi_\delta$} (b4);
\draw[port] (b2) -- node[lab,right=1.5pt,text=ports] {$\Phi_{\!B}$} (b3);

\draw[line width=0.7pt,draw=soft,-{Latex[length=1.8mm,width=1.5mm]}] (5.14,1.81) -- (5.62,1.81);

\node[head] at (5.75,3.32) {\textbf{(b)}};
\fill[box] (5.75,0.62) rectangle (8.7,3.0);
\draw[line width=0.5pt,draw=black!28,densely dashed] (7.225,0.74) -- (7.225,2.88);
\node[tag] at (6.02,2.74) {$A$};
\node[tag] at (8.43,2.74) {$B$};
\node[site]  (c1) at (6.25,1.81) {1};
\node[psite] (c2) at (7.225,2.52) {2};
\node[psite] (c3) at (7.225,1.10) {3};
\node[site]  (c4) at (8.2,1.81) {4};
\draw[link] (c1) -- (c2);
\draw[link] (c1) -- (c3);
\draw[link] (c2) -- (c4);
\draw[link] (c3) -- (c4);
\fill[black!5] (7.225,1.81) circle[radius=0.22];
\draw[line width=0.6pt,draw=soft,-{Latex[length=1.5mm,width=1.3mm]}]
  (7.225,1.81)++(20:0.33) arc[start angle=20,end angle=320,radius=0.33];
\node[lab] at (7.225,1.81) {$\Phi$};

\end{tikzpicture}
\caption{\textbf{The setting.} (a)~Training. Two fragments of a network are run and measured separately.
Circles are sites, lines are couplings, each with a strength and a hidden phase $\varphi$. Standard measurements
of a fragment do not depend on the phases. A correlation between sites 2 and 3 (blue), the \emph{port}, gives
the phase difference $\PhiA$ or $\PhiB$ between the two couplings of the fragment. (b)~Test. In the composition
an excitation goes from site 1 to site 4 along two paths, which interfere at site 4. The output probability
$P_4$ depends on the loop phase $\Phi=\PhiA+\PhiB$. It is not measured in training.}
\label{fig:setting}
\end{figure}

\paragraph{The setting.}
We consider a network of \emph{sites}, each a two-level system such as a qubit, and an \emph{excitation} that
hops between them. Two sites are joined by a \emph{coupling}, which moves the excitation from one site to the
other with a certain \emph{strength} and adds a \emph{phase} to its amplitude. A \emph{fragment} is a group of
couplings that is run and measured on its own. A \emph{learner} is any procedure that turns data into a
prediction. It receives data on each fragment separately and is then asked about a \emph{composition}, in which
the fragments are applied one after the other.

The smallest network that shows the problem has four sites (\cref{fig:setting}). We call it the
\emph{diamond}. Fragment $A$ couples site 1 to sites 2 and 3, and fragment $B$ couples sites 2 and 3 to site 4.
In the composition, an excitation that starts at site 1 can reach site 4 along two paths, through site 2 or
through site 3. The quantity to predict is the \emph{output probability} $P_4$, the probability of finding
the excitation at site 4. The two paths interfere there, and $P_4=c_0+C\cos(\PhiA+\PhiB)$. The constants $c_0$
and $C$ depend on the strengths. The angle $\PhiA$ is the difference between the phases of the two couplings
of $A$, and $\PhiB$ is the same for $B$. As the sum $\PhiA+\PhiB$ varies, $P_4$ goes from $c_0-C$, when the two
paths cancel, to $c_0+C$, when they reinforce. We call $C$ the \emph{contrast}.

\paragraph{The failure.}
The standard measurement of a fragment records where the excitation is found, and gives the
\emph{populations} of the sites. In fragment $A$ alone the excitation goes from site 1 to site 2 or to site 3,
and the two branches never meet. The populations therefore depend on the strengths and are the same for every
value of the phases, and the same holds for $B$. A learner that has seen only populations knows $c_0$ and $C$
and knows nothing about $\PhiA+\PhiB$. Its best prediction is the constant $c_0$, with a mean absolute error of
$2C/\pi\approx0.64\,C$ when the phases are uniformly distributed, and more shots do not reduce this error.

\paragraph{The remedy.}
The phase difference $\PhiA$ is a property of fragment $A$ alone, so it can be measured without $B$. After $A$
has acted, the excitation is spread over sites 2 and 3, and $\PhiA$ is the relative phase of the two branches.
A \emph{correlation} between the two sites reveals it: both sites are measured in a rotated basis and the two
outcomes are multiplied. Two choices of the basis, the two \emph{quadratures}, give averages proportional to
$\cos\PhiA$ and to $\sin\PhiA$. The same measurement on $B$ gives $\PhiB$. Sites 2 and 3 are where the two
paths pass from one fragment to the other, and we call this pair the \emph{port} of the fragment.

One quadrature per fragment is not enough. With the cosine quadrature alone the learner knows $|\PhiA|$ and
$|\PhiB|$ and not the two signs. Two values of the output remain compatible with the data, and more shots of
the same measurements do not choose between them: the mean absolute error cannot fall below
$(2/\pi)^2C\approx0.41\,C$ (\cref{sec:ambiguity}). With both quadratures the signs are fixed, and the error
falls to zero as the shots grow. Four measurement settings, two on each fragment, are therefore enough to
predict the composition. One can also measure the correlations along each of the four couplings, which we call
\emph{links}. This takes eight settings and also determines the output. Which of the two choices is more
precise at a fixed number of shots depends on the strengths of the couplings.

\paragraph{Results.}
The diamond is the simplest case. Our statements hold for networks with any number of sites and of excitations,
for fragments without closed loops, and for noise that commutes with rotations of the phase references:
relaxation, dephasing, interactions of the $ZZ$ kind and readout errors are of this kind, and coherent errors
about $X$ or $Y$ are not.

The starting point is a symmetry. Rotating the phase reference of each site changes the hidden phases and
leaves every standard measurement of a fragment as it is. It follows that the output of a composition depends
only on the sums of the phases around the closed loops that the composition forms, and that each correlation
measured on a fragment gives one combination of the hidden phases (\cref{thm:symmetry}). That only the phases
around loops are observable is known \citep{zimboras2013,neill2021}. The theorem states it in the form that we
need, for fragments that are measured separately, with noise and with several excitations.

Our main result is a criterion that decides whether a set of measurements on the fragments determines the
output of the composition (\cref{thm:rule}). The sets are taken from a fixed menu: the populations, and the two
quadratures of the correlation of any pair of sites of a fragment. The criterion is necessary and sufficient
for almost every phase configuration, when the amplitudes and the offsets of the correlations are known. Sets
with both quadratures of every correlation need no such knowledge (\cref{prop:references}). The criterion asks
that the combinations of phases on which the output depends can be built from the measured ones, and that no
sign ambiguity of the kind described above changes the output.

We then quantify the consequences. A set of measurements that leaves an ambiguity keeps an error at every
number of shots (\cref{thm:kinds}). For a loop through several fragments, two quadratures at the port of each
fragment are the smallest set that determines the output: the number of settings does not grow with the number
of hidden phases, while the shots that they need depend on the amplitude of the port correlation. No single
measurement is informative by itself: its value appears only together with measurements on the other
fragments, so a rule that scores one candidate measurement at a time starts from a tie (\cref{prop:goals}).
This is an instance of the known failure of greedy selection when tests are complementary
\citep{golovin2010}. The impossibility results hold for every learner. The predictions that reach zero error
come from estimators that are given the structure of the network and not its phases.

\paragraph{Experiments.}
We check these statements in numerical simulations and on two superconducting quantum processors, on which we
run the diamond on four qubits (\cref{sec:numerics,sec:device}). On these processors the phase of a coupling is
set by the control software. The hidden phases of the runs are therefore phases that we program at random and
keep sealed until the local data have been read: the runs test the theory under the noise of a real device, and
they do not characterise an unknown phase of the hardware. A real device adds an offset to the output, reduces
the contrast and shifts the phase of the interference, and no measurement of a part sees these three constants.
On each processor we therefore first measure three reference compositions, which calibrate them. Measurements
on the separate fragments then predict the output for other phase configurations, provided that the response of
the device is stable in between. The error is largest with populations alone, smaller when every link is
measured, and smallest when the two ports are measured (\cref{fig:device}). The last comparison depends on the
strengths (\cref{sec:shots}), and both runs use strengths for which the theory favours the ports.

\paragraph{Organisation.}
\Cref{sec:setting} defines the setting in general. \Cref{sec:symmetry} states the symmetry, and \cref{sec:rule}
the criterion and its consequences. \Cref{sec:shots} gives the error at finite shot budgets.
\Cref{sec:numerics,sec:device} report the numerical and the device experiments, \cref{sec:related} places the
work, and \cref{sec:limits} concludes.

\section{Setting}
\label{sec:setting}

\paragraph{Sites and exchanges.}
The sites are $1,\dots,n$. The operator $N_k$ counts the excitations of site $k$, and $S^+_k$ adds one. A
coupling is a \emph{phased exchange} on an ordered pair of sites $(i,j)$, with a strength $t\in(0,\pi/2)$ and a
phase $\varphi\in[0,2\pi)$:
\begin{equation}
U_{ij}(t,\varphi)=\exp\!\big[-\ii\,t\,\big(\ee^{\ii\varphi}S^+_iS^-_j+\ee^{-\ii\varphi}S^-_iS^+_j\big)\big].
\label{eq:exchange}
\end{equation}
It moves excitations between the two sites and keeps their number, and from here on we call it an exchange. On
qubits it is the excitation-conserving family of two-qubit gates $\mathrm{XY}(\beta,\theta)$
\citep{abrams2020,foxen2020}, whose phase is that of the drive relative to the frames of the two qubits. A phase
in $\{0,\pi\}$ is a sign of the coupling.

\paragraph{Fragments, worlds, settings, questions.}
A \emph{fragment} is a fixed sequence of exchanges on a few sites, each followed by the noise of the device.
Its structure (which pairs, in which order) is known. The phases are the hidden part: a \emph{world} is the
vector $\varphi=(\varphi_1,\dots,\varphi_k)$ of all hidden phases, that is, one phase configuration. A
\emph{local setting} prepares given sites of one fragment in the upper level, runs the fragment alone, and
measures either every site in the number basis, which gives the populations, or one \emph{quadrature} of a
pair of sites $(x,y)$: the product of the outcomes of
\begin{equation}
X_xX_y \qquad\text{or}\qquad X_xY_y ,
\label{eq:quadratures}
\end{equation}
of which a shot returns $\pm1$. The \emph{training protocol} uses the number basis only. A \emph{design} $D$
adds quadrature settings, and every shot counts against one budget $N$. A \emph{question} is the probability of
an outcome of the number basis after a composition, which is never run during training. Its \emph{answer}
$f(\varphi)$ is the value in the world $\varphi$,
that is, the output probability of the composed network for that phase configuration. The questions are known
in advance \citep{hubotter2024}. A design \emph{fixes} an answer in a world
$\varphi$ when every world with the same outcome probabilities in all its settings has the answer $f(\varphi)$.
We then also say that the design \emph{determines} the output.

\paragraph{Assumptions.}
\textbf{(A1)} The exchanges of a fragment form no cycle, in the graph with one edge for each hidden phase.
\textbf{(A2)} The noise is \emph{phase covariant}: every channel that acts after an exchange, between two
fragments or before a measurement commutes with the rotation of the phase references
$G_\theta=\exp(\ii\sum_k\theta_kN_k)$, for all angles $\theta$, and does not depend on the world. Relaxation,
dephasing, errors and interactions that are functions of the $N_k$ (a detuning, $ZZ$ crosstalk), depolarising
noise and readout errors in the number basis are of this kind \citep{filippov2020,smirne2016}. A rotation about
$X$ or $Y$ is not. \textbf{(A3)} The $X$ and $Y$ axes of each site, its \emph{phase reference}, are the same in all
experiments. Statements about mean errors take the hidden phases independent and uniform. The strengths need
not be known, except where a statement says so.

\paragraph{Running example: the diamond.}
In the diamond of \cref{fig:setting}, fragment $A$ is the exchange $(1,2)$ followed by $(1,3)$, with phases
$\varphi_\alpha$ and $\varphi_\gamma$, and fragment $B$ is $(2,4)$ followed by $(3,4)$, with phases
$\varphi_\beta$ and $\varphi_\delta$. Site 1 is the \emph{source} and sites 2 and 3 are the \emph{arms}. The
question is the population of site 4 after $A$ and then $B$, from one excitation on site 1. Without noise its
answer is
\begin{equation}
\begin{gathered}
f(\varphi) = c_0 + C\cos\Phi, \qquad \Phi=\PhiA+\PhiB,\\
\PhiA=\varphi_\alpha-\varphi_\gamma,\qquad \PhiB=\varphi_\beta-\varphi_\delta,
\end{gathered}
\label{eq:diamond}
\end{equation}
where $c_0$ and the contrast $C$ depend on the strengths only (\cref{app:diamond}). Errors are in units of $C$.

\section{A symmetry of the hidden phases}
\label{sec:symmetry}

Rotating the phase reference of site $k$ by an angle $\theta_k$ multiplies $S^+_k$ by $\ee^{\ii\theta_k}$, so for an
exchange on $(i,j)$
\begin{equation}
G_\theta\,U_{ij}(t,\varphi)\,G_\theta^{-1}=U_{ij}(t,\varphi+\theta_i-\theta_j).
\label{eq:turn}
\end{equation}
A rotation of the phase references is a change of the world: it adds to the phase of each exchange the difference of the
angles of its two sites. We write $\dd\theta$ for this change. A \emph{mode} is an integer combination
$m\cdot\varphi$ of the hidden phases, $m\in\Z^k$, and a function of the world has the mode $m$ when its Fourier
series contains $\ee^{\ii m\cdot\varphi}$. A mode is \emph{closed} when $m\cdot\dd\theta=0$ for every $\theta$:
the closed modes are the integer combinations of the phases around the loops of the graph.

\begin{theorem}[Symmetry]
\label{thm:symmetry}
Assume (A2), preparations with given sites in the upper level, and questions in the number basis.
\begin{enumerate}[label=(\roman*)]
\item \emph{Any program.} For every sequence of exchanges and every $\theta$, the worlds $\varphi$ and
  $\varphi+\dd\theta$ give the same outcome probabilities. So every mode of an answer is closed: an answer
  depends on the world only through the phases around the loops of the graph of its program.
\item \emph{A fragment alone.} Under (A1) the outcome probabilities of the training protocol do not depend on
  the world: in the world $\varphi$ the fragment acts as in the world $0$ with the phase references rotated by
  site angles
  $\theta(\varphi)$, where $\dd\theta(\varphi)=\varphi$.
\item \emph{A pair of sites.} Under (A1), let $a_{xy}\in\{-1,0,1\}^k$ be the path that connects the sites $x$
  and $y$ of a fragment, so that $\theta_x(\varphi)-\theta_y(\varphi)=a_{xy}\cdot\varphi$. The two quadratures
  of the pair have the means
  \begin{equation}
  \begin{aligned}
  \langle X_xX_y\rangle&=A\cos(a_{xy}\cdot\varphi-\omega),\\
  \langle X_xY_y\rangle&=-A\sin(a_{xy}\cdot\varphi-\omega),
  \end{aligned}
  \label{eq:means}
  \end{equation}
  where the amplitude $A\ge0$ and the offset $\omega$ depend on the strengths, the preparation and the noise,
  and not on the world.
\item \emph{One loop through two fragments.} Let two fragments satisfy (A1), share two sites that each of them
  connects, and run one after the other. With $\Phi$ the phase around the loop, every answer is
  \begin{equation}
  f(\varphi)=c_0+C\cos(\Phi-\omega_C),
  \label{eq:loopanswer}
  \end{equation}
  with three constants of the device, for any number of excitations.
\end{enumerate}
\end{theorem}

The proofs are in \cref{app:proofs}, with the count of the modes for any sequence of fragments: two fragments
that share three sites give seven. By (ii) the training data have the same law in every world, so the
two-point argument \citep{yu1997,tsybakov2009} applies.

\begin{proposition}[Floor]
\label{prop:floor}
Under (A1) and (A2), with uniform phases, every learner trained in the number basis has a mean absolute error of
at least $2C/\pi\approx0.637\,C$ and a mean squared error of at least $C^2/2$ on a loop
answer~\eqref{eq:loopanswer}, at every number of shots and for any adaptive order of the settings.
\end{proposition}

With hidden signs, that is, with phases restricted to $\{0,\pi\}$, the first \emph{floor} is $C$. More shots of
the same kind leave the floors unchanged.

\paragraph{Modes of the local settings, and phase references.}
By (iii) every quadrature setting has one mode. A setting on the two sites of one exchange is a \emph{link}
setting, and one on two sites shared with another fragment is a \emph{port} setting. In the diamond, fragment
$A$ has the modes $\varphi_\alpha$ on the pair $(1,2)$, $\varphi_\gamma$ on $(1,3)$ and $\PhiA$ on $(2,3)$, and
similarly for $B$: 14 settings in all (\cref{app:diamond}). (A3) asks for a reference that is common to the
experiments and for no absolute one, because by (i) a rotation of the phase references that is the same in all
experiments
changes no closed mode: on a processor, phase coherence across control channels with tracked frames
\citep{mckay2017,abrams2020}. A phase that the composition adds at the junction between two fragments is a
covariant channel, and it changes only $\omega_C$ (\cref{app:proofs}).

\section{Local settings that determine the output probability}
\label{sec:rule}

We start from the ambiguity that one quadrature per fragment leaves in the diamond, because each condition of
the general criterion excludes an error of this kind. We then state when both quadratures suffice
(\cref{prop:references}), the criterion for every set of settings (\cref{thm:rule}), the cost of an ambiguity
(\cref{thm:kinds}) and the smallest sets that determine the output (\cref{prop:goals}).

\subsection{An ambiguity that shots do not remove}
\label{sec:ambiguity}

We make the example of the introduction quantitative. Take the diamond without noise and one quadrature of the
port of each fragment, $X_2X_3$ on $A$ and on $B$. By~\eqref{eq:means} the two means are proportional to
$\cos\PhiA$ and to $\cos\PhiB$, so the four choices of the signs of $\PhiA$ and $\PhiB$ give the same data. On
them the answer~\eqref{eq:diamond} takes two values,
\begin{equation}
c_0+C\cos(|\PhiA|+|\PhiB|) \quad\text{and}\quad c_0+C\cos(|\PhiA|-|\PhiB|),
\label{eq:twovalues}
\end{equation}
which are equally likely given the data when the phases are uniform. The best prediction lies between them,
with an absolute error of half their distance, $C\,|\sin\PhiA\sin\PhiB|$, at every number of shots. Its mean
over the phases is $(2/\pi)^2C\approx0.405\,C$. The second quadrature, $X_2Y_3$, has a mean proportional to the
sine of the same angle and gives its sign, so the two quadratures of the two ports fix the answer.

Three features of this example carry over to every set of settings. The ambiguity is discrete. It is a
\emph{mirror image} of an angle around a known offset, one for each mode that is measured in a single
quadrature. And it counts only when the mirror images change the answer: reversing the two signs together
leaves the values~\eqref{eq:twovalues} as they are.

\subsection{With both quadratures}

By~\eqref{eq:means} the two quadratures of a pair give its angle $a_{xy}\cdot\varphi-\omega$ modulo $2\pi$. We
say that a design $D$ \emph{measures} a mode when it contains both quadratures of a pair with that mode, from
one preparation and with $A>0$. Let $\Ltwo(D)$ be the set of integer combinations of the modes that $D$
measures, and $\Lone(D)$ that of the modes of all the settings of $D$.

\begin{proposition}[Both quadratures, and reference compositions]
\label{prop:references}
Assume (A1) to (A3), and let $f(\varphi)=\sum_{m\in M}c_m\ee^{\ii m\cdot\varphi}$ be an answer with the set of
modes $M$.
\begin{enumerate}[label=(\roman*)]
\item If $M\subseteq\Ltwo(D)$, the data of $D$ give an angle $\lambda_j=a_j\cdot\varphi-\omega_j$ for each
  measured mode, and $f(\varphi)=\sum_{m\in M}b_m\ee^{\ii k_m\cdot\lambda(\varphi)}$ in every world, where the
  integers $k_m$ write $m$ on the measured modes and the $b_m$ are constants of the device, as many real
  numbers as $M$ has elements. The answers of that many compositions in worlds drawn at random fix them with
  probability one (three for one loop: an offset, a contrast and an angle), and then the local data of a new
  world give its answer. Without noise, with one excitation and known strengths, they follow from the
  strengths.
\item If some $m\in M$ is not in $\Lone(D)$, then for almost every world there is another world with the same
  outcome probabilities in every setting of $D$ and a different answer, whatever is measured in other worlds.
\end{enumerate}
\end{proposition}

The reference compositions calibrate the device: they are measured once, in worlds whose hidden phases need
not be known. The combinations are integer, and this matters. If $D$ measures the modes $2x$ and $y$, the mode
$x+y$ lies in their real span and is not fixed, because $x$ is known only up to $\pi$. The estimability
condition of optimal design, that the gradient of the target lies in the range of the information matrix
\citep{pukelsheim1993,rothenberg1971}, is the real version: it certifies that the answer is fixed near a world,
and it misses ambiguities that are far apart. When no local mode contains a phase of the answer, (ii) says that
only compositions help, as in \citet{sevi2026}.

\subsection{The criterion for every set of settings}

Between (i) and (ii) are the sets in which every mode of the answer is a combination of the modes of the
settings and some modes have one quadrature only: in the diamond, 9,574 of the 12,910 sets of one to eight
settings. One quadrature returns the cosine of an angle and leaves the angle or its mirror image around the
offset. Let the settings of $D$ be $s=1,\dots,d$, with means
$A_s\cos(a_s\cdot\varphi-\omega_s)$ and $A_s>0$. A \emph{pattern} is a choice of signs
$\varepsilon\in\{\pm1\}^d$, a mirror image or none for each setting, and a \emph{relation} is a vector
$n\in\Z^d$ with $\sum_sn_sa_s=0$. $D$ \emph{admits} a pattern when, for every relation,
\begin{equation}
\sum_sn_s\varepsilon_sa_s=0 \qquad\text{and}\qquad 2\!\!\sum_{s:\,\varepsilon_s=-1}\!\!n_s\omega_s\in2\pi\Z .
\label{eq:admitted}
\end{equation}
For an admitted pattern and a mode $m=\sum_sk_sa_s$ of $\Lone(D)$, let
$T_\varepsilon m=\sum_sk_s\varepsilon_sa_s$ and $\tau_\varepsilon(m)=2\sum_{s:\,\varepsilon_s=-1}k_s\omega_s$.
By~\eqref{eq:admitted} they do not depend on the choice of the $k_s$. Let $f_\varepsilon$ be the answer with
each term $c_m\ee^{\ii m\cdot\varphi}$ replaced by
$c_m\ee^{\ii(T_\varepsilon m\cdot\varphi+\tau_\varepsilon(m))}$.

With these definitions the criterion, which is the main result of the paper, is the following.

\begin{theorem}[Criterion]
\label{thm:rule}
Assume (A1) to (A3), and let the constants $A_s,\omega_s$ be known.
\begin{enumerate}[label=(\roman*)]
\item $D$ fixes the answer in almost every world if and only if $M\subseteq\Lone(D)$ and $f_\varepsilon=f$
  for every pattern that $D$ admits. Otherwise, for almost every world there is another world with the same
  outcome probabilities in every setting of $D$ and a different answer.
\item Let the answer be $c_0+C\cos(m\cdot\varphi-\omega_C)$ with $C\neq0$, let every setting act on one
  fragment, and let $m$ have a part $m_F\neq0$ on at least two fragments. Then $D$ fixes the answer in almost
  every world if and only if, for each of these fragments, $m_F\in\Lone(D_F)$ and $T_\varepsilon m_F=m_F$ for
  every pattern admitted by the settings $D_F$ of $D$ on $F$.
\end{enumerate}
\end{theorem}

In words: each setting leaves two candidates for its angle. Relations among the modes tie the candidates
together, because when three modes add to zero their angles add to a known constant. What survives is the group
of the admitted patterns, and the answer is fixed when every one of them leaves it as it is. In the example of
\cref{sec:ambiguity} the two settings have independent modes, every pattern is admitted, and the pattern that
reverses one sign changes the answer. Three cases show the rule at work (\cref{app:proofs}). \emph{Both
quadratures} of a mode are left alone by every admitted
pattern, which is \cref{prop:references}(i). Settings with \emph{independent modes} have no relation and admit
every pattern, so no such set fixes a loop answer: every fragment of the loop needs more settings than
independent modes. In a \emph{triangle}, one setting on each of the pairs $(x,y)$, $(y,z)$ and $(x,z)$ of a
fragment fixes the three angles exactly when $2(\omega_{xy}+\omega_{yz}-\omega_{xz})$ is not a multiple of
$2\pi$. In the diamond without noise this number is $\pi$ times the number of $X\,Y$ settings among the three.

In the diamond without noise, 2,075 of the 12,910 sets fix the answer: none with fewer than four settings, one
with four, the two quadratures of the two ports, and 22, 174, 644 and 1,234 with five to eight. The count
depends on the offsets, so it changes on a noisy device (\cref{app:numerics}). With phases restricted to
$\{0,\pi\}$ the rule is linear algebra modulo 2.

\subsection{The cost of an ambiguity}

\Cref{thm:kinds} gives the cost of an ambiguity, in a narrower setting than that of the criterion: an answer
with one harmonic, on a loop through at least two fragments, with hidden phases that are independent and
uniform.

\begin{theorem}[Fixed, or an error that no number of shots removes]
\label{thm:kinds}
In the setting of \cref{thm:rule}(ii), let the hidden phases be independent and uniform, and let each setting
have any number of shots.
\begin{enumerate}[label=(\roman*)]
\item If $D$ fixes the answer in almost every world, the smallest mean error of a prediction from the data
  tends to zero when the shots of every setting grow.
\item If it does not, every prediction from the data has a mean absolute error of at least
  $(2/\pi)^2C\approx0.405\,C$ and a mean squared error of at least $C^2/4$, at every number of shots.
\end{enumerate}
\end{theorem}

The proof shows that an admitted pattern is an exact symmetry of the joint law of the world and the data, at
every number of shots, so the data cannot tell a world from its mirror images (\cref{app:proofs}). A set of the
second kind keeps at least $2/\pi$ of the absolute error and half of the squared error of no added setting,
and the constants cannot be improved: the example of \cref{sec:ambiguity} attains $(2/\pi)^2C$.

\subsection{A minimal prescription, and two budgets}
\label{sec:consequences}

\Cref{prop:goals} gives the smallest sets that fix a loop answer, for the loops of \cref{thm:kinds} and for
the settings of this paper, the two quadratures of pairs of sites of one fragment. It also compares this goal
with the goal of identifying the whole world.

Let a loop pass through $J\ge2$ fragments, each a tree with $k_F$ exchanges, so that there are $k=\sum_Fk_F$
hidden phases. The loop enters and leaves each fragment at two sites, its port, and a \emph{port design} has
both quadratures of the port of every fragment.

\begin{proposition}[Two goals, two budgets]
\label{prop:goals}
Let the hidden phases be independent and uniform.
\begin{enumerate}[label=(\roman*)]
\item \emph{The answer.} A set that fixes the answer in almost every world has at least two settings on every
  fragment, so $2J$ in all, and a set of $2J$ settings fixes it if and only if it is a port design.
\item \emph{The world.} A set that fixes every hidden phase in almost every world has at least $k_F+1$ settings
  on every fragment, so $k+J$ in all. Among the sets of $B\le k$ settings, those that leave the smallest
  family of compatible worlds have linearly independent modes. None of them fixes the answer, and each keeps
  the errors of \cref{thm:kinds}(ii).
\item \emph{From one goal to the other.} A port design leaves $k-J$ phases free. If the two sites of every
  port are joined by at least two exchanges, its data are independent of each single hidden phase, at every
  number of shots.
\item \emph{A fragment left out.} If some fragment of the loop has no setting, the data are independent of the
  answer, at every number of shots.
\end{enumerate}
\end{proposition}

These numbers count settings. The shots that a port setting needs grow as $1/A^2$ with the amplitude $A$ of the
port correlation (\cref{sec:shots}), which depends on the fragment.
For every number of settings from $2J$ to $k+J-1$ the answer can be fixed and the world cannot. In the diamond
the answer takes four settings and the world six. With two exchanges on each arm of $A$ the world takes eight
and the answer still four. A criterion that scores a set by what it leaves of the hidden phases gives a port
design the score of no data, and it prefers sets of the second kind: of the 1,001 sets of four settings of the
diamond, the 240 that leave the fewest compatible worlds have independent modes, and the one that
world-oriented criteria choose keeps a mean error of $16C/\pi^3\approx0.516\,C$. A design that follows the
Fisher information in the true world puts all the shots of a fragment on one quadrature, so it is of the second
kind too \citep{rodriguez2021} (\cref{app:proofs}). Point (iv) is the structure of additive
secret sharing \citep{shamir1979}, with the loop phase as the secret and the fragments holding its shares. So
every first added setting has zero value for the answer, and a criterion that scores one setting at a time by
its information on the answer, as EPIG does \citep{bickford2023}, starts from a tie among all settings.

\section{Prediction error at finite shot budgets}
\label{sec:shots}

This section gives the error of the best prediction when every local setting has a finite number of shots. Its
main feature is a product: each part of the loop contributes one factor, the quality with which its data fix
its share of the loop phase.

Write a one-loop answer as $f=c_0+C\cos\Phi$ with $\Phi=c+\sum_{j=1}^Js_ju_j$, where $s_j=\pm1$ and the
angles $u_j$ are the \emph{parts} of the loop: the two port phases in the diamond, or its four link phases. Let
$\mathcal D_j$ be the data that depend on the part $u_j$, $\rho_j=\E[\ee^{\ii s_ju_j}\mid\mathcal D_j]$,
$q_j=\E|\rho_j|^2$ and $w_j=\E[\rho_j^2]$. If the parts are independent and uniform, the smallest mean squared
error is, at every number of shots (\cref{thm:product} in \cref{app:proofs}),
\begin{equation}
\frac{C^2}{2}\Big(1-\prod_{j}q_j-\re\big(\ee^{2\ii c}\textstyle\prod_jw_j\big)\Big).
\label{eq:product}
\end{equation}
The \emph{quality} $q_j\in[0,1]$ is 0 when the data of a part say nothing and 1 when they fix it, and $w_j=0$
with both quadratures at equal shots. A part with no data keeps the error at the floor, whatever the shots on
the other parts. The gain of a setting is proportional to the product of the qualities of the other parts.
This is the tie of \cref{sec:consequences} in numbers: the reduction of uncertainty on the answer is not
submodular, which is the assumption behind the guarantees of one-at-a-time selection in transductive active
learning \citep{hubotter2024}. A fragment whose settings do not fix its part has a quality of at most $1/2$, which is
\cref{thm:kinds}(ii) for the squared loss. With many shots $q=1-v/n$, with
$v\approx1/A^2$ for a mode of amplitude $A$, and \cref{prop:budget} in \cref{app:proofs} gives the best split
of a budget and compares a port with the two links that give its phase: for a source that keeps the population
$p_1$ and sends $p_2,p_3$ to its arms, the port is better exactly when $\sqrt{p_1}<\sqrt{p_2}+\sqrt{p_3}$, to
leading order. The training shots
give these populations, so a rule that knows nothing about the hidden part can make the comparison: on nine
instances of the diamond it picks the best of four candidates in at least $99.7\%$ of the cells
(\cref{app:numerics}).

\section{Numerical experiments}
\label{sec:numerics}

The simulations test three statements: that at finite shots the designs behave as the closed forms say, with
floors for the sets that leave an ambiguity; that the symmetry holds with noise and with a second excitation,
and fails smoothly under noise that is not covariant; and that the criterion decides every set of settings,
with scores of the two kinds of \cref{thm:kinds}.

\paragraph{Protocol.}
Each experiment was specified before its run in a document that fixed the systems, the learners, the seeds and
quantitative pass criteria. With the device runs there are 120 such criteria, and 119 hold. \Cref{app:numerics}
reports the one that failed and two further criteria, written after it for a run on new data, which hold.
Unless stated otherwise the simulations have one excitation and no noise, and errors are mean absolute errors
over worlds and shots, in units of $C$.

\begin{figure*}[t]
\centering
\includegraphics[width=\widefigure]{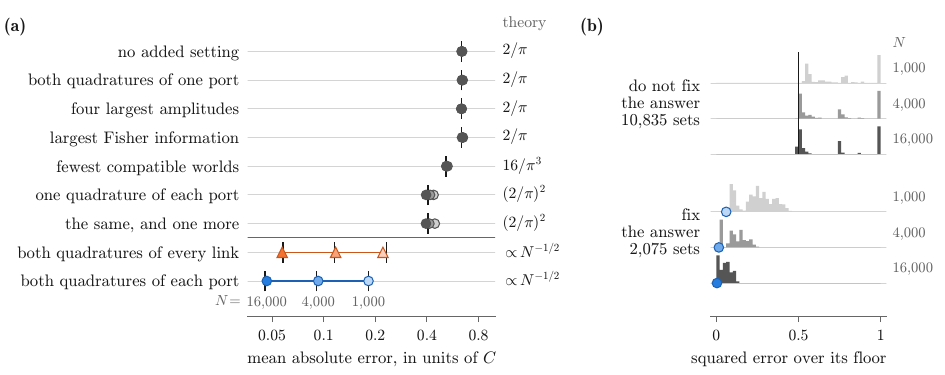}
\caption{\textbf{Numerical experiments on the diamond.} (a)~Mean absolute error on the output probability of the
composed network for nine
sets of added settings at $1{,}000$, $4{,}000$ and $16{,}000$ shots (lighter markers: fewer shots; black ticks:
theory). Seven designs do not fix the answer: they sit on three floors given in closed form, and 16 times the
shots leave them there. The design with the largest Fisher information is chosen in the true world.
(b)~Squared error over its floor for all 12,910 sets of one to eight settings at the same three budgets $N$,
split by \cref{thm:rule}. The sets that fix the answer approach zero as the budget grows. The others stay above
the bound $1/2$ of \cref{thm:kinds} (black line) up to the sampling error of the scores, $0.006$, and a third of
them are exactly at the floor. Each histogram is scaled to its largest bin. Blue markers: the port design, the
best of all sets at each budget.}
\label{fig:numerics}
\end{figure*}

\paragraph{Nine designs.}
\Cref{fig:numerics}a shows nine fixed designs on the \emph{reference diamond}, with strengths
$(t_\alpha,t_\beta,t_\gamma,t_\delta)=(\pi/4,\pi/4,\pi/6,\pi/6)$ and half of the shots on the added settings.
Seven designs are of the second kind. They do not improve with the budget and stay near three floors, each
predicted in closed form: $2/\pi$ for no added setting, for both quadratures on one fragment only, for the four
settings of largest amplitude and for the design that follows the Fisher information; $16/\pi^3$ for the
settings that world-oriented and one-at-a-time selection criteria choose; and $(2/\pi)^2$, the bound of
\cref{thm:kinds}, for one quadrature per fragment. The two designs that fix the answer fall as $N^{-1/2}$ along
the first-order values of \cref{prop:budget}: the port design reaches $0.047\,C$ at $N=16{,}000$, and every
link is $1.21$ to $1.26$ times higher. Hidden signs, five selection criteria and a learner that fits the
strengths together with the phases give the same picture (\cref{app:numerics}).

\paragraph{Noise, and two excitations.}
We simulated the full register with density matrices, with one and with two excitations, under relaxation,
dephasing, an error about $Z$ on each qubit and a $ZZ$ interaction between every pair, on four systems with one
or two loops (\cref{app:numerics}). Every point of \cref{thm:symmetry} holds to rounding error ($10^{-15}$), and
with three reference compositions, or seven for three shared sites, local data predict the probability of every
outcome in new worlds within $4\times10^{-15}$. A rotation by an angle $x$ about $X$ on every qubit after every
exchange, which is not covariant, breaks this smoothly: the mean error on the diamond is $0.007$, $0.026$,
$0.10$ and $0.39$ of the contrast for $x=0.01$, $0.02$, $0.04$ and $0.08$ rad, against $0.66$ for a constant
prediction, and it grows as $x^2$. \Cref{thm:rule} agrees with a search for a second world with the same data
and another answer in all 888 cases that we tested, and the counts of \cref{prop:goals} hold on two systems with
six hidden phases.

\paragraph{Every set of settings.}
For each of the 12,910 sets of one to eight of the 14 settings of the reference diamond, \cref{thm:rule} says
whether the set fixes the answer, and \cref{thm:product} gives its error at a budget from the law of each port
phase given the data, sampled 8,000 times for every set and number of shots (\cref{fig:numerics}b).
The two kinds separate at every budget. The 2,075 sets that fix the answer have squared errors of $0.06$ to
$0.45$ of the floor at $N=1{,}000$, of $0.015$ to $0.26$ at $4{,}000$ and of $0.0035$ to $0.14$ at $16{,}000$,
and every one of them falls with the budget. The 10,835 others stay between one half and one. Their smallest
scores are $0.52$, $0.49$ and $0.48$, and those below one half are within the sampling error: the lowest,
$0.484\pm0.006$, is $0.5025\pm0.0014$ in an independent simulation with 15 times the samples. At each budget
the best set is the port design.

\section{Two superconducting processors}
\label{sec:device}

The device experiment tests two statements on processors whose noise is covariant only in part: that local
measurements on the fragments predict compositions with other phases, and that, among local measurements that
are sensitive to the phases, the pair of sites matters. We ran the diamond on four qubits of two processors
that are reached through public cloud services: \texttt{ibm\_fez}, an IBM Heron processor \citep{ibmquantum},
and Tuna-17, a 17-qubit transmon processor of Quantum Inspire \citep{quantuminspire}. Tuna-17 has rings of four
qubits and runs the diamond as defined. \texttt{ibm\_fez} has none: there the composition has one more full
exchange between $A$ and $B$, which belongs to no local experiment (\cref{app:device}). Each exchange is
compiled into two controlled-$Z$ gates and single-qubit rotations, with strengths for which $c_0=C=0.375$
without noise. Its phase is a pair of opposite rotations about $Z$ around a fixed exchange, so the hidden
phases are programmed; on \texttt{ibm\_fez} they are changes of frame in the control software
\citep{mckay2017}. No error mitigation of the services is used. The analysis keeps the outcomes with exactly
one excitation for the populations, and corrects the correlations for the assignment errors of the readout.

\paragraph{Calibration and test.}
A world is a random choice of the four phases, which we program and keep sealed until the local data have been
read. For each world we measure the fragments alone (populations, the two quadratures of each port, the two
quadratures of each link) and the composition, at the loop phase of the world and with a quarter of a turn
added, in the same job or run. By \cref{thm:symmetry}(iv) the answer on a device with covariant noise is
$c'+C'\cos(\Phi_{\mathrm{loc}}+\Delta)$, with $\Phi_{\mathrm{loc}}$ the loop phase that the local settings
give: noise lowers the contrast, and the noise and the junction set the phase shift $\Delta$. No local
experiment contains the junction, so on each processor we calibrate these three constants of the response using
the compositions of three \emph{reference} worlds (\cref{prop:references}). Every other world is a \emph{test},
held out from the calibration: its two compositions, the same circuit with other programmed phases, are
predicted from its local data alone and then compared with the measurement. There are 8 test worlds on
\texttt{ibm\_fez} and 12 on Tuna-17. Prediction requires the junction phase to remain stable between
calibration and test. A phase at the junction that is the same in every composition is absorbed in $\Delta$. A
new phase at every composition, uniform and independent, would bring the error back to the floor of
\cref{prop:floor} whatever the local data are (\cref{app:proofs}).

Three estimators, which we call learners as in the theory, predict each test value. Each is given the structure
of the network and fits the constants of the response on the references. \textsc{pop} uses populations and
predicts the constant $c'$. \textsc{links} reads the loop phase from the phases of the four links, each
measured in both quadratures. \textsc{ports} reads it from the two port phases, with half as many settings and
the same local shots in the test worlds. The criteria were fixed before each run (\cref{app:device}).

\begin{figure*}[t]
\centering
\includegraphics[width=\widefigure]{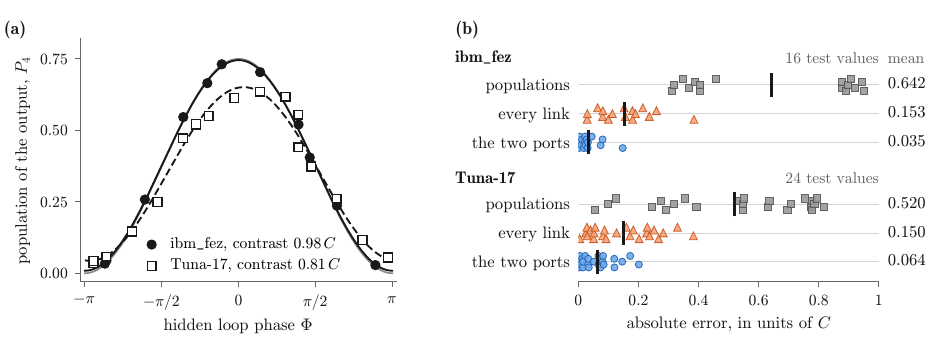}
\caption{\textbf{The diamond on two processors.} (a)~Measured population of the output after the composition against
the hidden loop phase of each world, with the fitted cosine law (black) and the law without noise (grey).
(b)~Absolute error of three learners on every test value, two for each test world, in units of the ideal contrast
$C=0.375$. Each value is predicted before its composition is read, from measurements on the two fragments alone,
after three reference compositions have calibrated the offset, the contrast and the phase shift of the processor.
Black bars and numbers: means. At the strengths of these runs, measuring the two ports gives a smaller error than
measuring every link, which is also sensitive to the phases, and both are far below populations.}
\label{fig:device}
\end{figure*}

\paragraph{Results.}
On both processors the answer follows a cosine of the programmed loop phase, with $98\%$ and $81\%$ of the
ideal contrast (\cref{fig:device}a). \Cref{fig:device}b compares the three learners on the test values, 16 from
the 8 test worlds of \texttt{ibm\_fez} and 24 from the 12 of Tuna-17. The two values of a world share their
local data, so they are not independent. On \texttt{ibm\_fez} the mean absolute error falls from $0.642\,C$
with populations to $0.153\,C$ with the links and to $0.035\,C$ with the ports. On Tuna-17 it falls from
$0.520\,C$ to $0.150\,C$ and to $0.064\,C$. The first step is the gain from making the hidden phases accessible
to local measurements. The second step compares two designs that are both sensitive to the phases. At the
strengths of these runs the theory favours the ports: the source of $A$ keeps one eighth of the excitation, so
the correlation of its port has an amplitude of $0.87$ without noise and those of its links $0.50$ and $0.43$.
On Tuna-17 the error of the links is $2.4$ times that of the ports. Resampling every count gives a $95\%$ range
from $1.35$ to $3.47$, which covers the shot noise and not the changes of $\Delta$ during the run, and
simulations of the experiment give median ratios of $1.7$ to $2.1$. On \texttt{ibm\_fez} the measured ratio is
$4.4$, and it overstates the effect: the error of \textsc{ports} is a favourable draw. In simulations of that
experiment the medians are $0.057\,C$ for the ports and $0.133\,C$ for the links, a ratio of $2.3$ to $2.4$. The
port settings read the loop phase to $0.05$ and $0.06$ rad on average.

\paragraph{Limits of the device evidence.}
The hidden phases are programmed. On a fragment without loops a programmed phase and a phase of the hardware
act in the same way, as a rotation of the phase references (\cref{thm:symmetry}), so the runs are a test of the
theory. They do not show that local data recover an unknown phase of the hardware: such a phase is the same in
every world, and the fit of $\Delta$ absorbs any constant, so the runs cannot tell whether the local settings
read it. The reference compositions fix three constants that no measurement of a part sees
(\cref{prop:references}). Among them the phase shift $\Delta$ is stable only for one schedule and over a short
time, because assumption (A3) holds on these devices only to that extent. $\Delta$ turns with a wait at the
junction, by about $0.12$ rad per microsecond on
\texttt{ibm\_fez} and by more than a radian per microsecond on Tuna-17, and on Tuna-17 it moved by $0.12$ rad
between the two measurements of the references, 13 minutes apart. Such changes remain in the error of
\textsc{ports}. The runs show that the composition can be predicted, and they do not show that predicting is
cheaper than measuring: each test world has its own compositions, and a direct measurement with their 2,000
shots has a standard deviation of at most $0.03\,C$. A saving would appear when $m$ versions of each fragment
are combined, with $2m$ local experiments for $m^2$ compositions, which these runs do not do. Both runs use
strengths for which \cref{prop:budget} favours the ports. A first look at strengths that favour the links had
three worlds on Tuna-17 and is not conclusive (\cref{app:device}), so that direction of the comparison rests on
the simulations. The noise of a processor is covariant only in part: errors of the single-qubit rotations are
not (\cref{sec:numerics} gives their effect in simulation).

\section{Related work}
\label{sec:related}

Design for a function of the parameters \citep{elfving1952,attia2018} and prediction-oriented active learning
\citep{bickford2023,hubotter2024} score data by what they say about a prediction and not about the parameters
\citep{houlsby2011}. Their one-at-a-time guarantees assume submodularity, which fails here (\cref{sec:shots}),
and \citet{golovin2010} prove that greedy answer-oriented rules can fail when tests are complementary.
Conditions for compositional generalisation are stated as identifiability results on which combinations must
appear in the training data \citep{wiedemer2023,schug2024}. The closest work is \citet{sevi2026}: components
observed separately, worlds that agree on the data and disagree on the composition, and a repair that measures
compositions, because their hidden part exists only when the components are together. Ours belongs to each
fragment and is visible to a second kind of local measurement.

In quantum machine learning, generalisation is mostly studied for test data drawn from the training
distribution. \citet{caro2023} prove out-of-distribution generalisation for learning a unitary, from product
states in training to entangled states in test. There the same process is probed in training and in test,
whereas here the composition is never probed in training. A shallow circuit can be learned by learning local
inversions and sewing them, with data from the whole circuit \citep{huang2024}. Compositional generalisation
has also been studied with variational circuits as models of meaning \citep{hawashin2025}, which is a
different sense of composition from the physical one of this paper.

The freedom that hides the phases is a gauge freedom of the kind met in the characterisation of devices. Gate
set tomography determines a set of gates up to a gauge that no experiment sees \citep{nielsen2021}, and in a
linear optical network the phases at the inputs and at the outputs are trivial, while the moduli alone do not
fix the others \citep{rahimi2013}. That only phases around loops are observable is
known for quantum walks \citep{zimboras2013}, for processors \citep{roushan2017,neill2021,rosen2024} and for
radio interferometers, where these invariants are the closure phases \citep{thyagarajan2022}; these works
characterise one system. Recovering angles from the cosines of
their integer combinations, with its sign ambiguity, is studied in imaging with incoherent light
\citep{peard2023,bojer2024} and in projected multi-reference alignment \citep{balanov2026}, which builds on
the dihedral case \citep{bendory2022}, for complete
families of relations and all the angles. \Cref{thm:rule} treats any subset of the relations, with offsets
fixed by the device and one target combination, and \cref{thm:kinds} gives the price of the signs that a
subset leaves open. We found no rule for which local settings on separate parts fix a composed prediction
(\cref{app:related}).

\section{Conclusions}
\label{sec:limits}

We asked which measurements on the parts of a quantum network make the network predictable once the parts
are connected. Connected parts interfere, and the phases that control the interference leave no trace in the
ordinary measurements of a part. They are visible, on each part alone, in a correlation between the sites at
which the interfering paths pass to the next part, and the two quadratures of this correlation give the phase
that the part contributes.

The theory turns this observation into a criterion, \cref{thm:rule}: a necessary and sufficient condition for a
set of local measurements, taken from populations and correlations of pairs of sites, to determine the output.
It holds for almost every phase configuration, for fragments without loops, and for correlations with known
amplitudes and offsets. It rests on the known fact that only the phases around closed loops are observable,
stated here as a symmetry under rotations of the local phase references. A set that fails the criterion keeps
an error at every number of shots, at least $2/\pi$ of the mean absolute error without added measurements for an
output with one harmonic and uniform phases. For a loop through several fragments, the smallest set that passes
it has two quadratures at the port of every fragment.

The experiments agree with these statements. In simulation the criterion gave the verdict of a direct search
in every case that we tested, and the sets of measurements of the diamond separate into those whose error
vanishes with more shots and those whose error does not. On two processors we programmed the phases and kept
them hidden from the estimators. After a calibration on three reference compositions, measurements on the
separate fragments predicted compositions with other phases, with a mean absolute error of $0.035\,C$ and
$0.064\,C$ when the two ports are measured and of $0.15\,C$ when every link is measured. Simulations of the two
experiments give ratios of about two between these errors, so the larger measured ratio, $4.4$, is in part a
favourable draw. The comparison holds at coupling strengths for which the theory favours the ports.

The limits are the following. The theory covers fragments without cycles, phase-covariant noise, and
preparations and questions in the number basis. Outside it are coherent errors about $X$ or $Y$, constants of
the device that drift, fragments with cycles and hidden transformations that do not commute.
\Cref{thm:rule,thm:kinds} take the amplitudes and the offsets of the settings as known, whereas a learner
estimates them, and the statements on mean errors take a uniform law for the hidden phases. The predictions
come from estimators that know the structure of the network, and a learner that has to find the structure is
not studied. The device evidence is a pair of pilots: four qubits, one run per processor, phases that are
programmed, three compositions for the calibration, and one set of strengths, for which the theory favours the
ports. The runs do not show a saving over a direct measurement of the compositions.

Two extensions follow. On a network with several loops the phases that matter depend on the question, so for a
fixed network and a fixed budget a different question about the output selects a different set of local
measurements. An experiment of this kind, with several versions of each fragment and all their combinations,
would show both the saving and the design of the data as a function of the composition to be predicted. For a
learning system, two quadratures at each port are a rule for selecting measurements that can be applied before
any constant of the device is known, while the criterion for other sets needs the amplitudes and the offsets.
In this class of networks the symmetry that hides the phases also tells which data on the parts a prediction
about the whole needs. Whether this extends to hidden transformations that do not commute is open.

\begin{acknowledgments}
We acknowledge the use of IBM Quantum services and of Quantum Inspire for this work. We used Claude (Anthropic)
and ChatGPT (OpenAI) as a support for the writing of the text and of the code. The authors are responsible for
all content.
\end{acknowledgments}

\appendix

\section{The diamond and its local settings}
\label{app:diamond}

On a state with one excitation and amplitudes $a_1,\dots,a_n$, the exchange~\eqref{eq:exchange} acts as
$a_i\mapsto\cos t\,a_i-\ii\,\ee^{\ii\varphi}\sin t\,a_j$ and
$a_j\mapsto\cos t\,a_j-\ii\,\ee^{-\ii\varphi}\sin t\,a_i$. From one excitation on site 1 and without noise,
fragment $A$ gives the amplitudes
$a_1=\cos t_\alpha\cos t_\gamma$, $a_2=-\ii\,\ee^{-\ii\varphi_\alpha}\sin t_\alpha$ and
$a_3=-\ii\,\ee^{-\ii\varphi_\gamma}\cos t_\alpha\sin t_\gamma$. After $B$ the amplitude of site 4 is
\begin{equation}
\begin{gathered}
a_4=-\ee^{-\ii(\varphi_\alpha+\varphi_\beta)}A_2-\ee^{-\ii(\varphi_\gamma+\varphi_\delta)}A_3,\\
A_2=\sin t_\alpha\sin t_\beta\cos t_\delta,\qquad A_3=\cos t_\alpha\sin t_\gamma\sin t_\delta,
\end{gathered}
\end{equation}
one term for each path, so that the answer is \cref{eq:diamond} with $c_0=A_2^2+A_3^2$ and $C=2A_2A_3$. The
\emph{reference diamond} has $(t_\alpha,t_\beta,t_\gamma,t_\delta)=(\pi/4,\pi/4,\pi/6,\pi/6)$, $c_0=7/32$ and
$C=\sqrt6/16\approx0.153$. The training settings are the populations of $A$ from site 1 and of $B$ from site 2
and from site 3. The 14 local settings whose mean depends on the hidden phases are the two quadratures of seven
pairs: on $A$ from site 1, the pairs $(1,2)$, $(1,3)$ and $(2,3)$, with modes $\varphi_\alpha$,
$\varphi_\gamma$ and $\PhiA$; on $B$ from site 2, the pairs $(2,3)$, $(2,4)$ and $(3,4)$, with modes $\PhiB$,
$\varphi_\beta$ and $\varphi_\delta$; and on $B$ from site 3 the pair $(3,4)$, with mode $\varphi_\delta$. The
four settings on the pair $(2,3)$ are the port settings, and the others are link settings. With one excitation
the mean of $S^+_xS^-_y$ is $\conj{a_x}a_y$, of modulus $\sqrt{p_xp_y}$ for populations $p$.

\section{Proofs}
\label{app:proofs}

Every statement was also checked numerically, by brute force on grids of phases or by simulation of the register.

\paragraph{The symmetry (\cref{thm:symmetry}).}
Since $G_\theta S^+_kG_\theta^{-1}=\ee^{\ii\theta_k}S^+_k$, \cref{eq:turn} holds. (i) Let $\mathcal P_\varphi$
be the channel of a program in the world $\varphi$. By \cref{eq:turn} and (A2),
$G_\theta\,\mathcal P_\varphi[G_\theta^{-1}\rho\,G_\theta]\,G_\theta^{-1}=\mathcal P_{\varphi+\dd\theta}[\rho]$.
The preparation is unchanged by $G_\theta$, which is diagonal in the number basis, so the two worlds give the
same outcome probabilities. Every entry of an exchange in the number basis is a constant times
$\ee^{\ii\varphi}$, $1$ or $\ee^{-\ii\varphi}$, so an answer is a finite sum
$f(\varphi)=\sum_mc_m\ee^{\ii m\cdot\varphi}$, and $f(\varphi+\dd\theta)=f(\varphi)$ for all $\theta$ forces
$c_m=0$ unless $m\cdot\dd\theta=0$ for every $\theta$, because distinct modes are linearly independent
functions. Let $\partial m(s)$ be the sum of the entries of $m$ on the exchanges with first site $s$ minus the
sum on those with second site $s$, so that $m\cdot\dd\theta=\sum_s\theta_s\,\partial m(s)$: a mode is closed
when $\partial m=0$. For a spanning forest of the graph, each edge $e$ outside it closes one loop $l_e$, and a
closed $m$ equals $\sum_em_e\,l_e$, because the difference is closed and supported on the forest. So an answer
is a function of the phases of these loops, one for each of the $E-V+P$ edges outside the forest ($E$ hidden
phases, $V$ sites, $P$ connected parts).

(ii) Under (A1) the graph is a forest. Give the angle 0 to one site of each connected part. The condition
$\theta_i-\theta_j=\varphi_e$ along the one path to any other site fixes its angle as a signed sum of the
phases of the path. With $G=G_{\theta(\varphi)}$, each exchange is $U_{ij}(t,\varphi_e)=G\,U_{ij}(t,0)\,G^{-1}$,
the noise commutes with $G$, and in the product every $G^{-1}$ meets the next $G$:
$\mathcal E_\varphi[\rho]=G\,\mathcal E_0[G^{-1}\rho\,G]\,G^{-1}$. For a preparation $\rho_0$ as in the
statement the final state is $G\,\mathcal E_0[\rho_0]\,G^{-1}$, with the outcome probabilities of the world 0.

(iii) In that state the mean of $S^+_xS^-_y$ is
$\ee^{-\ii(\theta_x-\theta_y)}z_0=\ee^{-\ii a_{xy}\cdot\varphi}z_0$, with $z_0$ its value in the world 0. The
state commutes with the number of excitations of each connected part, so the mean of $S^+_xS^+_y$ vanishes, and
with $X=S^++S^-$ and $Y=\ii(S^+-S^-)$ the means of $X_xX_y$ and $X_xY_y$ are twice the real and the imaginary
part of $z_0\,\ee^{-\ii a_{xy}\cdot\varphi}$: this is \cref{eq:means} with $z_0=(A/2)\,\ee^{\ii\omega}$.

(iv) Let a program run the fragments $F_1,\dots,F_J$, each under (A1). By (ii) its channel is the product of
the $\mathcal E^r_0$ with the rotation by $\theta^r-\theta^{r+1}$ between $\mathcal E^r_0$ and
$\mathcal E^{r+1}_0$. Write a state as a sum of operators $|x\rangle\langle y|$ of the number basis and call
$x-y\in\{-1,0,1\}^n$ the \emph{charge} of the operator: a rotation by $\theta$ multiplies an operator of charge $q$
by $\ee^{\ii q\cdot\theta}$. The preparation has charge 0, and the outcome probabilities are the part of charge
0 at the end. $\mathcal E^r_0$ commutes with the rotations that are constant on each connected part of $F_r$, so it
changes a charge by a vector with sum zero on each of those parts. A term with charge $q^r$ after
$\mathcal E^r_0$ collects the factor $\exp(\ii\sum_rc^r\cdot\theta^r(\varphi))$, with $c^r=q^r-q^{r-1}$ and
$\sum_rc^r=0$, and a site that only $F_r$ touches has $c^r=0$. For two fragments $c^1=-c^2=q^1$, with entries
in $\{-1,0,1\}$ on the shared sites and sum zero on each connected part of each fragment. With two shared sites
$u,v$ in one part of each fragment, $q^1$ is $0$ or $\pm(\delta_u-\delta_v)$: the modes are $0$ and $\pm\Phi$.
With three shared sites there are seven such vectors.

\paragraph{The floor (\cref{prop:floor}).}
By \cref{thm:symmetry}(ii) each outcome of the training protocol has the same law in every world, whatever
rule chose its setting given the earlier outcomes. By induction the whole record, and so the prediction, is
independent of the world. If the data are independent of the answer $f=c_0+C\cos(\Phi-\omega_C)$ and $\Phi$ is
uniform, the best prediction for the absolute loss is the median $c_0$, with mean error
$C\,\E|\cos\Phi|=2C/\pi$, and for the squared loss it is the mean $c_0$, with error $C^2/2$. With signs the
answer takes two values $2C$ apart, each with probability $1/2$, and the floor is $C$.

\paragraph{Both quadratures (\cref{prop:references}).}
(i) By \cref{eq:means} the two means of a measured mode $a_j$ give
$\lambda_j=a_j\cdot\varphi-\omega_j$ modulo $2\pi$. For $m=\sum_jk_ja_j$,
$m\cdot\varphi=k\cdot\lambda+k\cdot\omega$, so $c_m\ee^{\ii m\cdot\varphi}=b_m\ee^{\ii k\cdot\lambda}$ with
$b_m=c_m\ee^{\ii k\cdot\omega}$ and $b_{-m}=\conj{b_m}$. For $|M|$ worlds the equations
$f(\varphi^r)=\sum_mb_m\ee^{\ii k_m\cdot\lambda(\varphi^r)}$ are linear in the $b_m$, and their determinant is a
trigonometric polynomial in the worlds that is not zero, because distinct modes are linearly independent
functions: it differs from zero for almost every choice of the worlds. Without noise and with one excitation,
$z_0$ is a product of amplitudes that the strengths give (\cref{app:diamond}).

(ii) Write $L=\Lone(D)$ and let $m\in M$ with $m\notin L$. Let $\Lambda=\{a+nm:\ a\in L,\ n\in\Z\}$. If some
positive multiple of $m$ lies in $L$, let $r\ge2$ be the smallest positive integer with $rm\in L$ and put
$\kappa=2\pi/r$; otherwise put $\kappa=1$. The map $g(a+nm)=n\kappa$, read modulo $2\pi$, is well defined on
$\Lambda$ and additive. $\Lambda$ is a group of integer vectors, so it has a basis $u_1,\dots,u_s$ of linearly
independent vectors, and there is a real vector $h$ with $u_i\cdot h=g(u_i)$ for every $i$. Then $a\cdot h$ is
a multiple of $2\pi$ for every $a\in L$, and $m\cdot h=\kappa$ is not. The worlds $\varphi$ and $\varphi+h$
have the same mean, and so the same outcome probabilities, in every setting of $D$, and the training data do
not depend on the world. The difference of the two answers is a trigonometric polynomial in which the
coefficient of the mode $m$ is $c_m(\ee^{\ii m\cdot h}-1)\ne0$, so it vanishes only on a set of worlds of
measure zero. A prediction for a world is a function of its local data and of what was measured elsewhere, so
it has the same law in the two worlds. If every hidden phase is $0$ or $\pi$, the same proof over the field
with two elements gives the rule for signs.

\paragraph{Every set of settings (\cref{thm:rule}).}
\emph{A fact on angles.} The system $a_s\cdot x=b_s$ modulo $2\pi$, for every $s$, has a solution exactly when
$\sum_sn_sb_s\in2\pi\Z$ for every relation $n$. One direction is immediate. For the other, the integer
combinations of the $a_s$ have a basis $u_1,\dots,u_r$ of linearly independent vectors. Write
$a_s=\sum_iC_{si}u_i$ and $u_i=\sum_sD_{is}a_s$ with integer coefficients, and take $x$ with
$u_i\cdot x=\sum_sD_{is}b_s$. Then $a_s\cdot x-b_s=\sum_tn_tb_t$ with $n_t=\sum_iC_{si}D_{it}-\delta_{st}$,
and this $n$ is a relation.

Two worlds have the same means in every setting of $D$ exactly when, for some pattern $\varepsilon$,
$a_s\cdot\varphi'-\omega_s=\varepsilon_s(a_s\cdot\varphi-\omega_s)$ modulo $2\pi$ for every $s$. For this
system $b_s=\omega_s+\varepsilon_s(a_s\cdot\varphi-\omega_s)$, and for a relation $n$ the sum $\sum_sn_sb_s$ is
$(\sum_sn_s\varepsilon_sa_s)\cdot\varphi+2\sum_{s:\,\varepsilon_s=-1}n_s\omega_s$. If the pattern is admitted
this is a multiple of $2\pi$ in every world, and the fact gives solutions. If the first condition of
\cref{eq:admitted} fails for a relation, a nonzero integer combination of the phases has to take one given
value, which holds on a set of worlds of measure zero. If the first condition holds for every relation and the
second fails for one, there is no solution. On a solution $\varphi'$ of an admitted pattern,
$m\cdot\varphi'=\sum_sk_sb_s=T_\varepsilon m\cdot\varphi+\tau_\varepsilon(m)$ for $m=\sum_sk_sa_s$, so
$f(\varphi')=f_\varepsilon(\varphi)$. Two choices of the $k_s$ differ by a relation, for which
\cref{eq:admitted} gives the same $T_\varepsilon m$ and the same $\tau_\varepsilon(m)$ modulo $2\pi$. The
admitted patterns form a group under the product of the signs.

(i) Outside a set of worlds of measure zero, the worlds with the data of $\varphi$ are the solutions for the
admitted patterns. If $M\subseteq\Lone(D)$ and $f_\varepsilon=f$ for all of them, the answer is $f(\varphi)$ on
each. If a mode is outside $\Lone(D)$, \cref{prop:references}(ii) applies. If $f_\varepsilon\ne f$ for an
admitted pattern, the difference is a trigonometric polynomial that is not zero, so it differs from zero in
almost every world.

(ii) Modes of settings on different fragments have no phase in common. So every relation is a sum of relations
within single fragments, a pattern is admitted by $D$ exactly when its part on each fragment is admitted by
$D_F$, and $T_\varepsilon$ acts on each $m_F$ by the signs of $F$. The modes of the answer are $0$ and $\pm m$,
so $f_\varepsilon=f$ means $T_\varepsilon m=m$ with $\tau_\varepsilon(m)\in2\pi\Z$, or $T_\varepsilon m=-m$ with
$\tau_\varepsilon(m)\in2\omega_C+2\pi\Z$. If $T_\varepsilon m_F=m_F$ for every $F$, then $T_\varepsilon m=m$,
the coefficients $k_s$ of the reversed settings form a relation, because their combination is
$(m-T_\varepsilon m)/2=0$, and \cref{eq:admitted} for it gives $\tau_\varepsilon(m)\in2\pi\Z$. Conversely, if a
pattern admitted by $D_F$ moves $m_F$, extend it by $+1$ on the other fragments. The result is admitted by $D$,
it changes the part of $m$ on $F$ and keeps the part on another fragment, which is not zero, so
$T_\varepsilon m$ is neither $m$ nor $-m$.

\emph{The three cases.} For two settings $s,s'$ with the same mode, the vector with $+1$ on $s$ and $-1$ on
$s'$ is a relation. The first condition gives $\varepsilon_s=\varepsilon_{s'}$, and with both signs $-1$ the
second asks that $2(\omega_s-\omega_{s'})\in2\pi\Z$, which fails for the two quadratures of a pair. With
independent modes there is no relation other than zero, every pattern is admitted, and reversing one setting
with $k_s\ne0$ moves $m_F$ by $2k_sa_s$. For a triangle, $a_{xy}+a_{yz}-a_{xz}=0$ generates the relations. The
first condition makes the three signs equal, and the second, for the reversal of all three, is the condition of
the text. Without noise and with one excitation $z_0=\conj{a_x}a_y$, so the three offsets satisfy the relation
of the modes for three $X\,X$ settings, and each $X\,Y$ setting changes its offset by $\pi/2$.

\paragraph{The cost of an ambiguity (\cref{thm:kinds}).}
\emph{A symmetry of the data.} Let $\beta_s=a_s\cdot\varphi$ modulo $2\pi$, and for an admitted pattern let
$R_\varepsilon\beta$ be the angles $\omega_s+\varepsilon_s(\beta_s-\omega_s)$. Then
$(R_\varepsilon\beta,\text{data})$ has the law of $(\beta,\text{data})$, at every number of shots. The law of
the data given the world depends on the world through the numbers $\cos(\beta_s-\omega_s)$, which
$R_\varepsilon$ keeps, so it is enough that $R_\varepsilon\beta$ has the law of $\beta$. The Fourier
coefficient $\E\,\ee^{\ii n\cdot\beta}$ is 1 when $n$ is a relation and 0 otherwise, because the world is
uniform. That of $R_\varepsilon\beta$ is
$\ee^{\ii\sum_sn_s\omega_s(1-\varepsilon_s)}\,\E\,\ee^{\ii n'\cdot\beta}$ with $n'_s=\varepsilon_sn_s$, and by
\cref{eq:admitted} $n'$ is a relation exactly when $n$ is one, with the factor in front equal to 1. In the same
way, for a vector $h$ with $a_s\cdot h\in2\pi\Z$ for every $s$, $(\varphi+h,\text{data})$ has the law of
$(\varphi,\text{data})$.

(ii) By \cref{thm:rule}(ii) there is a fragment $F$ with $m_F\ne0$ such that a pattern admitted by $D_F$ has
$T_\varepsilon m_F\ne m_F$, or such that $m_F\notin\Lone(D_F)$. Write $u=m_F\cdot\varphi$ and
$f=c_0+C\cos(u+v)$, where $v$ collects the other fragments and $\omega_C$. Another fragment has a part of $m$
different from zero, so $v$ is uniform, and $v$ with the data of the other fragments is independent of the
phases and of the data of $F$. In the first case let $u'$ be the same combination of the angles
$R_\varepsilon\beta$ as $u$ is of $\beta$, so that $u'=T_\varepsilon m_F\cdot\varphi+\tau_\varepsilon(m_F)$. By
the symmetry, $(u',\text{data})$ has the law of $(u,\text{data})$. So for every prediction $g$ of the data the
mean of $|f-g|$ equals the mean of $|c_0+C\cos(u'+v)-g|$, and each is at least half of the mean of
$C\,|\cos(u+v)-\cos(u'+v)|=2C\,|\sin\tfrac{u-u'}2|\,|\sin(\tfrac{u+u'}2+v)|$. The mean over $v$ of the second
factor is $2/\pi$. The first factor involves $w\cdot\varphi$ with $w=m_F-T_\varepsilon m_F\ne0$, which is
uniform, so its mean is $2/\pi$, and the bound is $(2/\pi)^2C$. For the squared loss, half of the sum of the two
squared errors is at least a quarter of the squared difference, and the mean of that quarter is
$C^2\,\E\sin^2\tfrac{u-u'}2\;\E\sin^2(\tfrac{u+u'}2+v)=C^2/4$. In the second case the proof of
\cref{prop:references}(ii) gives $h$ with $\kappa=m_F\cdot h\notin2\pi\Z$, and a multiple of $h$ has
$|\sin(\kappa/2)|\ge\sin(\pi/3)$. With $u'=u+\kappa$ the same computation gives the larger bounds
$(2/\pi)\sin(\pi/3)\,C$ and $3C^2/8$.

(i) Predict the answer of a world whose means are closest to the sample means. In a world outside the
exceptional set, the sample means tend to the true ones when the shots grow. The worlds form a compact set and
the means are continuous, so every limit of the chosen worlds has the data of the true one, and hence its
answer. The error is bounded, so its mean over the worlds tends to zero.

\paragraph{Two goals (\cref{prop:goals}).}
(i) By the case of independent modes, every fragment has at least two settings, with linearly dependent modes.
The mode of a pair has $\partial a=+1$ on one site of the pair and $-1$ on the other, so two such modes are
dependent only if they are equal or opposite, and then the two settings are on the same pair of sites. Their
combinations contain $m_F$ only if that pair is the port. The one relation is their difference, or their sum.
An admitted pattern then has two equal signs, and the reversal of both is admitted exactly when the two
offsets, or one and the opposite of the other, differ by a multiple of $\pi$. So two settings fix
$m_F\cdot\varphi$ exactly when they are the two quadratures of the port.
(ii) To fix every phase of $F$ the modes of $D_F$ must generate $\Z^{k_F}$, so there are at least $k_F$ of
them. With exactly $k_F$ they are independent, every pattern is admitted, and a pattern other than the identity
moves a single phase. For $B\le k$ settings, the vectors $h$ with $a_s\cdot h=0$ for every $s$ form a space of
dimension $k$ minus the rank of the modes, and $\varphi+h$ has the data of $\varphi$. The dimension is
smallest, $k-B$, exactly when the modes are independent, and then \cref{thm:kinds}(ii) applies.
(iii) A port design admits the identity only, so the worlds with the data of $\varphi$ are $\varphi+h$ with
$m_F\cdot h\in2\pi\Z$ for every $F$: one condition on the $k_F$ phases of each fragment. The data of $F$ depend
on the world through $u_F=m_F\cdot\varphi$. If an exchange $e$ of $F$ is not on the path between the port
sites, $u_F$ does not contain $\varphi_e$. If it is, $u_F$ is $\pm\varphi_e$ plus another phase of the path,
which is uniform and independent of $\varphi_e$, so $u_F$ is independent of $\varphi_e$.
(iv) Let $F$ have no setting. The part $m_F\cdot\varphi$ of the loop phase is an integer combination, with a
coefficient different from zero, of independent uniform phases, so it is uniform and independent of the phases
of the other fragments. The loop phase is then uniform whatever the other phases are, and the data depend on
the world through those phases only.

\paragraph{Three floors in closed form.}
The first floor, $(2/\pi)^2C$ with the cosine quadrature of each port, is derived in \cref{sec:ambiguity}.
A set with one quadrature of four independent modes leaves 16 compatible
worlds; 240 of the 1,001 sets of four settings are of this kind, and none leaves fewer. The one that the
world-oriented criteria choose has one quadrature of $\varphi_\alpha$, $\PhiA$, $\varphi_\beta$ and
$\varphi_\delta$, and leaves the four values $\cos(u\pm x\pm y)$ with $u=\PhiA$, $x=\varphi_\beta-\pi/2$ and
$y=\varphi_\delta-\pi/2$. For four equally likely numbers the smallest mean absolute error is a quarter of the
sum of the two largest minus the sum of the two smallest, here
\begin{multline*}
C\max\bigl(|\sin u\sin x\cos y|,\ |\sin u\cos x\sin y|,\\
|\cos u\sin x\sin y|\bigr),
\end{multline*}
with mean $3\,(2/\pi)^3C\int_0^{\pi/2}\cos^3u\,\dd u=16C/\pi^3$. For a shot with mean $\mu(\Phi)$ the Fisher information
is $\mu'^2/(1-\mu^2)$. For the port settings, with means $\pm A\cos\Phi$ and $A\sin\Phi$, the cosine quadrature
has more of it exactly when $|\sin\Phi|>|\cos\Phi|$, and near a world the variance of the answer,
$C^2\sin^2(\PhiA+\PhiB)\,(1/I_A+1/I_B)$ with $I_F$ the information on $\Phi_F$, is smallest with all the shots
of a fragment on one quadrature. The error then stays at or above $C|\sin\PhiA\sin\PhiB|$ with the cosine on
both fragments, $C|\cos\PhiA\cos\PhiB|$ with the sine on both, and the larger of the two with one of each. With
the quadrature of more information in the true world, the mean is $8/\pi^2$ when the two fragments get the same
quadrature and $4/\pi-8/\pi^2$ otherwise, each with probability $1/2$: $2/\pi$ in total.

\paragraph{Finite shots, and the budget.}
\begin{theorem}[Product law]
\label{thm:product}
Let the constants of the device be known, the parts $u_j$ of a loop independent and uniform, and let each
$\mathcal D_j$ depend on the world through $u_j$ alone. The smallest mean squared error on
$f=c_0+C\cos(c+\sum_js_ju_j)$ is \cref{eq:product}, for every number of shots. With both quadratures of a part
and the same shots on the two, $w_j=0$. With one part per fragment it holds for any local settings, with
$\mathcal D_j$ all the data of the fragment.
\end{theorem}

The parts are independent and each set of data depends on one part, so the parts are still independent given
the data. Then $\E[\ee^{\ii\Phi}\mid\text{data}]=\ee^{\ii c}\prod_j\rho_j=:R$, and the mean of $f$ given the
data is $c_0+C\,\re R$. It is the best prediction for the squared loss, with error
$C^2\,(\E\cos^2\Phi-\E(\re R)^2)$. One part is uniform, so $\E\cos^2\Phi=1/2$. For any complex number
$(\re R)^2=(|R|^2+\re R^2)/2$, and the sets of data are independent, so $\E|R|^2=\prod_jq_j$ and
$\E R^2=\ee^{2\ii c}\prod_jw_j$. If the two quadratures of a part have the same number of shots, turning $u_j$
by a quarter of a turn exchanges them up to a sign, so $\rho_j$ and $\ii\rho_j$ have the same law and $w_j=0$.
If the settings of a fragment do not fix its part, \cref{thm:kinds}(ii) with the other parts known gives
$q_j\le1/2$. For $n$ shots of each quadrature of a mode of amplitude $A$, to first order $q=1-v/n$, the
standard behaviour of the best estimate in a regular model, with $v\le(1-A^2/4)/A^2$.

\begin{proposition}[Budget, and ports against links]
\label{prop:budget}
Let the strengths be learned from $n_s$ shots of each training setting $s$, and each part $j$ have $n_j$ shots
per quadrature. To first order the mean squared error is $\sum_sT_s/n_s+(C^2/2)\sum_jv_j/n_j$, with $T_s$
set by the strengths. Under a budget $N=\sum_sn_s+2\sum_jn_j$ its smallest value is
$(\sum_s\sqrt{T_s}+C\sum_j\sqrt{v_j})^2/N$. With many shots a port is better than the two links that give it
exactly when $\sqrt{v_{\mathrm{port}}}<\sqrt{v_1}+\sqrt{v_2}$. For a source with populations $p_1$ left on itself
and $p_2,p_3$ on its arms this is, to leading order, $\sqrt{p_1}<\sqrt{p_2}+\sqrt{p_3}$.
\end{proposition}

The prediction puts the estimated populations and the estimated parts into the formula of the answer. To first
order, in a given world, its variance is $\sum_s g_s^{\!\top}K_sg_s/n_s+C^2\sin^2\Phi\sum_jv_j(u_j)/n_j$, where
$g_s$ is the gradient of the answer in the populations of the training setting $s$, $K_s$ the covariance of the
shares of one shot, and $v_j(u)/n_j$ the variance of the estimate of the part $j$. The mean over uniform phases
uses $\E[\sin^2\Phi\,v_j(u_j)]=v_j/2$ and gives the first formula with $T_s=\E[g_s^{\!\top}K_sg_s]$. Under a
linear budget, with cost 1 for a training setting and 2 for a part, the best shots are proportional to the
square root of the coefficient over the cost. For a port and its two links, in units of $C^2/2$, the
first-order errors are $v_{\mathrm{port}}/n$ and, at the best shares, $(\sqrt{v_1}+\sqrt{v_2})^2/n$. The
amplitudes are $2\sqrt{p_2p_3}$ for the port and $2\sqrt{p_1p_2}$, $2\sqrt{p_1p_3}$ for the links, and the
leading form $v=1/A^2$ gives the last condition. In the reference diamond a port has $v=3.75$ and the links
have $v=1.083$ ($\alpha$, $\beta$, $\delta$) and $5.083$ ($\gamma$): the best split puts 54\% of the shots on
the two ports, and every link costs $1.47$ times the shots of the two ports for the same error.

\paragraph{A phase at the junction.}
Let the composition rotate the phase reference of each shared site $k$ by an angle $\delta_k$ between $A$ and
$B$, a covariant channel.
For a loop through the shared sites $u$ and $v$ the answer is $c_0+C\cos(\Phi_{\mathrm{loc}}+\Delta)$ with
$\Delta=\delta_v-\delta_u$, where $\Phi_{\mathrm{loc}}$ is the loop phase that the local settings give. No local
program contains the junction, so no local data identify $\Delta$. If $\Delta$ is uniform, so is
$\Phi_{\mathrm{loc}}+\Delta$ whatever the local data are, and the floor $2C/\pi$ returns. A learner that sets
$\Delta=0$ has the error $2C\,|\sin(\Phi_{\mathrm{loc}}+\Delta/2)\sin(\Delta/2)|$, with mean
$(4C/\pi)\,|\sin(\Delta/2)|$: $0.508\,C\sigma$ to first order for a normal $\Delta$ with a small standard
deviation $\sigma$. A stable $\Delta$ is one of the constants that the reference compositions give.

\section{Numerical experiments}
\label{app:numerics}

\paragraph{Protocol.} Each experiment was specified in a written brief before its run: the systems, the data
model, the learners, the selection criteria with their rules for ties, the seeds, the number of trials and the pass
criteria, each with a number and a tolerance. The code was written from the brief and run once, a criterion that
fails is recorded as failed, and a brief is not changed after its run. A review then repeated each experiment on a
second machine, with code written from the brief alone or with independent checks of the stored records. The 120
criteria are: exact checks of the model, of the rule and of the floor with hidden signs (8, all hold); selection
criteria with hidden signs at finite shots (16, all hold); loops and irrelevant signs, hidden phases and fits from
random starts (29, of which 28 hold); finite shots, every set, the rule that reads the counts, frames and junctions
(32, all hold); the symmetry under noise, the rule for every set, the two kinds of sets and the two budgets (20, all
hold); and three device runs (6, 4 and 5, all hold). Two further criteria, written after the failure and before a
run on new data, hold.

\paragraph{Data, learners and criteria.}
A fraction of the budget $N$ is moved from the training settings to the added settings and shared equally among
them: a tenth with signs and a half with phases. With signs the learner is maximum likelihood over the patterns of
signs. With phases it computes the posterior of the two phases of each fragment on a grid, with a uniform prior, and
predicts the weighted median of the answer. A model that is given the structure of the diamond and has its four
strengths and its four phases free, fitted by maximum likelihood from 40 random starts in each of ten worlds,
behaves in the same way: with populations only its fits explain the data equally well and span the whole range of
the answer, with one quadrature per port they fall on two values, and with the port design every fit is within
$0.052\,C$ of the true answer. A selection criterion chooses the added settings after the training shots and before
any added shot, for a target (the world, or the answer) and with a scope (one setting at a time, or a whole set), in
the spirit of BALD \citep{houlsby2011} and of EPIG \citep{bickford2023}; EC$^2$ \citep{golovin2010} is used for a
design chosen before the data, which is outside the adaptive setting of its guarantee. With hidden signs there are
three small systems (a chain of three sites, the diamond, and the diamond with one sign that is irrelevant to the
question) and a ring of three fragments. A learner trained on populations stays at the floor at every budget. With a
tenth of the shots on the settings that the rule selects, the error in the diamond falls to $0.24$ of the floor at
300 shots and to $0.03$ at 10,000. On 100 random instances of the diamond the joint answer-oriented criterion brings
the error below a quarter of the floor in all 100, the world-oriented criteria in 5 and the one-at-a-time
answer-oriented criterion in 18, and in the ring only the joint answer-oriented criterion leaves the floor.

\paragraph{The criterion that failed.}
In the fits from random starts with one quadrature per port, the criterion asked that the good fits lie within
$0.1\,C$ of the two values $c_0+C\cos(|\PhiA|\pm|\PhiB|)$ at the true phases, and in two of the ten worlds one
group of fits was $0.107\,C$ and $0.115\,C$ away. With 5,000 shots these values have a standard deviation of
$0.012\,C$ to $0.062\,C$, so a correct theory and a correct code fail the criterion as written in $37.5\%$ of
the runs. The verdict stays in the records. Two new criteria fixed before a run on new data, among them the
original clause at 16 times the shots, hold.

\paragraph{Noise, two excitations, and the score of every set.}
The four systems are the diamond, two fragments that share three sites, a diamond with two exchanges on each
arm of $A$, and a loop through three fragments whose middle fragment is made of two separate exchanges. After
every exchange, and once more between two fragments, each qubit gets an error $\exp(-\ii zZ)$ with
$|z|\le0.11$ rad, every pair an interaction $\exp(-\ii\,0.15\,Z_aZ_b)$, and each qubit a relaxation with
probability $0.04$ and a phase flip with probability $0.05$. The control adds $\exp(-\ii xX)$ on every qubit;
with two excitations its errors are $0.014$, $0.057$, $0.28$ and $0.99$ of the contrast that the references
give, which itself falls by a quarter at the largest $x$. The search that
\cref{thm:rule} is compared with looks, on a grid of phases refined numerically, for a second world with the
same means and another port phase: for the 63 and 255 sets of settings of the two fragments of the diamond in
two generic worlds, and for the 63 sets of $A$ with the constants of two noisy devices. On one of these, with a
relaxation of $0.2$ and unequal interactions, the constant of a triangle is $0.70$ rad instead of 0, and 35 of
the 63 sets fix the port instead of 31. For \cref{fig:numerics}b there are 4,336 tables, one for each fragment,
set of its settings and number of shots, each with 8,000 samples of the hidden phases and of the outcomes and
with the law of the port phase on a grid of 2,048 values. The standard error of a score is at most $0.006$. At
$N=16{,}000$, 961 sets that do not fix the answer score below one half, 19 of them by more than two standard
errors and none by more than three; 3,523 are exactly at the floor, the 2,841 whose modes do not generate the
mode of the answer and 682 in which the mirror images on the two fragments leave no information.

\paragraph{Ports against links, and further checks.}
A rule that uses the training counts only estimates the strengths, evaluates \cref{prop:budget} for four
candidates (on each fragment, the port or the two links, with both quadratures) and measures the best one. On
the reference diamond its error is that of the port design: $0.182$, $0.089$ and $0.046\,C$ at the three
budgets, against first-order values of $0.182$, $0.091$ and $0.045$. On eight further instances, drawn so that
each candidate is the best one in two of them, it picks the best candidate in at least $99.7\%$ of the cells,
where a fixed choice loses: the two ports are $7\%$ to $29\%$ worse where a set with links is best, and every
link is $57\%$ and $204\%$ worse where the ports are best. The sets of four settings that the one-at-a-time
answer-oriented criterion and the two world-oriented criteria choose are exactly at the floor. With $p$ more
exchanges from the source to new sites, each with its own hidden phase, the error of the two ports at
$N=16{,}000$ is $0.047$, $0.046$ and $0.046\,C$ for $p=0$, 2 and 4, and measuring every link gives $1.8$ and
$2.5$ times as much at $p=2$ and 4. A phase at the junction unknown to the learner, normal with
standard deviation $0.05$, $0.1$ and $0.2$ rad, gives $0.053$, $0.072$ and $0.120\,C$ at $N=16{,}000$, against
$0.045\,C$ without it, and a uniform one gives $0.80\,C$.

\section{Device experiments}
\label{app:device}

\paragraph{Circuits and layouts.}
An exchange with a phase $\varphi$ on the ordered pair $(i,j)$ is the plain exchange between a rotation of
qubit $i$ around $Z$ by $-\varphi$ before it and by $+\varphi$ after it, compiled into two controlled-$Z$ gates
and single-qubit rotations. No routing, dynamical decoupling, twirling or error mitigation of the services is
used, and barriers give a fragment the same schedule alone and inside the composition. Tuna-17 has rings of
four qubits and the diamond runs as defined, on the ring with the largest contrast in three probe compositions.
The lattice of \texttt{ibm\_fez} has no ring of four qubits: the centre of a qubit with three neighbours is the
source of $A$, two neighbours are the arms, and between $A$ and $B$ a full exchange moves what $A$ left on the
centre to the third neighbour, so that the centre serves as the output of $B$. This exchange belongs to no
local experiment, so what it adds to the loop phase is part of the offset $\Delta$.

\paragraph{Worlds, shots and reading.}
A world has three population circuits, the two quadratures of each port and of each of the four links, and the
composition at the loop phase of the world and with a quarter of a turn added (two values, $y$ and $y_q$). On
\texttt{ibm\_fez} there are 3 reference worlds and 8 test worlds in one job of 147,200 shots: in a test world
500 shots for each port setting, 250 for each link setting and 2,000 for each composition. On Tuna-17 there are
3 reference worlds and 12 test worlds, with 1,000, 500 and 2,000 shots, in a run of 28 minutes. The phases go
to a sealed file that the analysis opens last. Populations, the output of the composition included, use the
outcomes with exactly one excitation. A
coherence of a pair is $X_xX_y+\ii X_xY_y$ from frequencies corrected for the assignment errors, and the local
loop phase is $\arg P_A-\arg P_B+\pi$ from the coherences of the two ports, or
$[\arg L_\gamma-\arg L_\alpha]+[\arg L_\delta-\arg L_\beta]$ from those of the four links. On the references each
learner fits $y=c+a\cos\Phi_{\mathrm{loc}}-b\sin\Phi_{\mathrm{loc}}$ and
$y_q=c-a\sin\Phi_{\mathrm{loc}}-b\cos\Phi_{\mathrm{loc}}$ by least squares, and it then predicts the two values
of every test world from that world's $\Phi_{\mathrm{loc}}$.

\paragraph{Criteria, statistics and reproducibility.}
The criteria fixed before the runs, with the values on \texttt{ibm\_fez} and on Tuna-17, are: a contrast of the
compositions against the sealed loop phase of at least $0.5\,C$ ($0.982$ and $0.810$), with a root mean square
residual of at most $0.15\,C$ ($0.022$ and $0.076$); a mean distance between the port loop phase and the sealed one
of at most $0.25$ rad ($0.050$ and $0.062$); an error on the test values of at most $0.20\,C$ for \textsc{ports}
($0.035$ and $0.064$), of at least $0.35\,C$ for \textsc{pop} ($0.642$ and $0.520$), and larger for \textsc{links}
than for \textsc{ports} ($0.153$ and $0.150$); and, on Tuna-17, offsets of the two halves of the run within $0.30$
rad of each other ($0.116$). On \texttt{ibm\_fez} the 11 worlds share one offset within the shot noise, equal to
zero within $0.01$ rad against the programmed loop phase, and waits of one and two microseconds before the second
fragment turn the loop phase at about $0.12$ rad per microsecond; on Tuna-17 the offset changed by about $0.1$ rad
from one circuit to the next during the first minutes of the run, and a wait of one microsecond moved it by more
than a radian. Redrawing the counts of every circuit from their own frequencies 2,000 times gives standard
deviations of $0.015\,C$ and $0.011\,C$ for the error of \textsc{ports} and of $0.042\,C$ and $0.032\,C$ for
\textsc{links}, and the comparison keeps its direction in 1,998 and 1,997 of the redraws. In 1,000 simulations of
the experiment on \texttt{ibm\_fez}, at the level of noise closest to the run, the medians are $0.057\,C$ for
\textsc{ports} and $0.133\,C$ for \textsc{links}, and about $4\%$ of them have an error of \textsc{ports} below that
of the run. On Tuna-17 the medians are $0.050\,C$ and $0.105\,C$ with an offset that changes by $0.03$ rad from one
circuit to the next, as assumed before the run, and $0.067\,C$ and $0.115\,C$ with a change of $0.10$ rad, close to
what the run shows. The median ratios are $2.08$ and $1.71$. On \texttt{ibm\_fez} the reference worlds give the
ports more local shots than the links: read again with the same local shots, the error of \textsc{ports} is
$0.038\,C$. A first look at strengths for which the links should read the loop phase about $1.4$ times better had
three worlds on Tuna-17 and is not conclusive. A first run on three qubits of \texttt{ibm\_fez}, a chain with one
hidden sign, gave the sign in 16 of 16 instances from one local quadrature. For each experiment the repository holds
the brief, the code, the raw results, the review and the errata; the device runs store the bits of every shot, the
programs as sent and the sealed phases. Code and records will be released with the paper.

\section{Further related work}
\label{app:related}

Transductive active learning \citep{hubotter2024} is the closest general frame for the choice of the data:
local settings are the accessible region and compositions are the targets. Networks trained separately agree up to
transformations that training does not fix, and joining them needs data through the joined model or a common
reference \citep{bansal2021,moschella2023}. A local measurement of the hopping phase of a gate is a published
calibration step \citep{foxen2020,abrams2020}, and in linear optics a device characterised alone is known up to
phases on its ports \citep{laing2012,rausell2024}. In the works on angles from cosines the signs are found
from the redundancy of the relations, by an algorithm \citep{peard2023,bojer2024} or, for a generic signal, up
to one reflection \citep{balanov2026}, building on the dihedral case, where two moments of the data fix a generic
signal up to shifts and a reflection \citep{bendory2022}. That an answer which the data do not fix keeps an
error at every sample size is the standard two-point argument; specific here are the sets of settings of that
kind and the value of the floor.

\bibliographystyle{IEEEtranN}
\bibliography{refs}

\end{document}